\documentclass[reprint,aps,prb,amsmath,amssymb,superscriptaddress,floatfix]{revtex4-2}

\usepackage{graphicx}
\usepackage{bm}
\usepackage[T1]{fontenc}
\usepackage{xcolor}
\usepackage[colorlinks=true,linkcolor=blue]{hyperref}

\newcommand{\Hcp}{H_{c2\perp}}

\newcommand{\Rsq}{R_\square}
\newcommand{\dV}{d_\mathrm{V}}
\usepackage{orcidlink}
\usepackage{placeins}
\makeatletter
\newwrite\SM@aux
\AtBeginDocument{\immediate\openout\SM@aux=\jobname.smaux
  \immediate\write\SM@aux{\string\bibstyle{apsrev4-2}}%
  \immediate\write\SM@aux{\string\bibdata{\jobname Notes,refs}}%
  \immediate\write\SM@aux{\string\citation{REVTEX42Control}}%
  \immediate\write\SM@aux{\string\citation{apsrev42Control}}}
\newcommand{\citeS}[1]{\immediate\write\SM@aux{\string\citation{#1}}%
  \def\SM@keys{}\@for\SM@k:=#1\do{\edef\SM@keys{\ifx\SM@keys\@empty\else\SM@keys,\fi S:\SM@k}}%
  {\@fileswfalse\renewcommand\citenumfont[1]{S##1}\expandafter\cite\expandafter{\SM@keys}}}
\makeatother

\ifdefined\Part\else\def\Part{all}\fi
\def\PartMain{main}\def\PartSM{sm}
\newif\ifshowmain \showmaintrue
\newif\ifshowsm \showsmtrue
\ifx\Part\PartMain \showsmfalse\fi
\ifx\Part\PartSM \showmainfalse\fi

\begin{document}
\ifshowmain

\title{Field-induced shift and broadening of the superconducting transition in strained epitaxial V/Pd bilayers}

\author{Sven Backlund}%
\affiliation{Department of Physics and Astronomy, Uppsala University, Box 524, SE-751 20 Uppsala, Sweden}

\author{Daniel Primetzhofer \orcidlink{0000-0002-5815-3742}}
\affiliation{Department of Physics and Astronomy, Uppsala University, Box 524, SE-751 20 Uppsala, Sweden}

\author{Gunnar K. P\'alsson \orcidlink{0000-0001-5997-8597}}
\affiliation{Department of Physics and Astronomy, Uppsala University, Box 524, SE-751 20 Uppsala, Sweden}

\author{Vassilios Kapaklis \orcidlink{0000-0002-6105-1659}}
\email[Contact author: ]{vassilios.kapaklis@physics.uu.se}
\affiliation{Department of Physics and Astronomy, Uppsala University, Box 524, SE-751 20 Uppsala, Sweden}

\begin{abstract}
Vanadium films are candidates for superconducting electrodes in Josephson junctions, where any finite resistance of the electrodes causes dissipation. We measure the resistive transition of two Pd-capped epitaxial V films on MgO(001), 122 and 90\,\AA{} thick, in a perpendicular magnetic field. The two films have nearly the same extrapolated resistive upper critical field but exhibit a different response. In the thicker film, the field mainly shifts the transition to lower temperatures, and after correction for this shift the low-resistance parts of the curves approximately coincide. In the thinner film, the field also broadens the low-resistance tail, which is approximately Arrhenius, consistent with thermally activated vortex motion. This film has a higher sheet resistance and a lower transition temperature $T_c$, and hence a softer vortex lattice. If the uncapped V had the bulk $T_c$, the proximity effect of the Pd cap would account for the $T_c$ of the thicker film. The thinner film has an additional suppression of $T_c$, together with an out-of-plane expansion of its V lattice beyond the elastic prediction.
\end{abstract}

\maketitle

\section{Introduction}
\label{sec:intro}
\begin{figure*}[t]
\includegraphics[width=\textwidth]{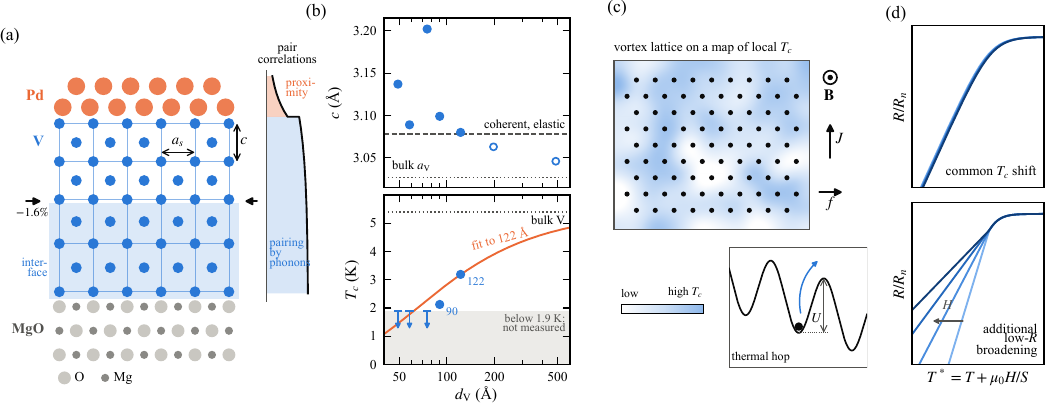}
\caption{(a) Schematic cross section of MgO(001)/V/Pd, with the in-plane compression to $a_s=a_\mathrm{MgO}/\sqrt{2}$ exaggerated. (b) Out-of-plane lattice parameter $c$ and $T_c$ versus V thickness (Table~\ref{tab:struct}). Open circles: thicker, partially relaxed films~\cite{Backlund2025}. Dashed line: $c$ of a coherent film with elastic response. Dotted lines: bulk V. The solid line is Eq.~(\ref{eq:cooper}) with $d_\mathrm{Pd}=4.8$\,nm, the bulk $T_{c0}$, and $\eta=0.32$ fitted to the 122\,\AA{} film. Downward arrows: films without a transition above 1.9\,K, the lowest temperature of the measurements (shaded). (c) Schematic of vortices in a film whose local $T_c$ varies (color scale). The current exerts a force $f$ on the vortices, and pinned vortices move by thermally activated hops over barriers $U$ (inset). (d) Schematic resistance versus the equivalent temperature $T^*=T+\mu_0H/S$ for increasing field, where $S$ is the magnitude of the slope of the perpendicular upper critical field near $T_c$. Top: the field only lowers every local $T_c$ by the same amount. Bottom: additional broadening, for example, by thermally activated vortex motion.}
\label{fig:concept}
\end{figure*}

Aluminum is the usual material for the Josephson junctions of superconducting qubits, and recent gains in qubit coherence have come from changes of the superconducting materials~\cite{deLeon2021,Place2021}. Niobium has been used for qubit films, whose coherence depends on grain size and oxidation~\cite{Premkumar2021}, and for trilayer junctions~\cite{Anferov2024}. Vanadium, directly above niobium in the periodic table, is a less explored candidate for junction electrodes. Its bulk superconducting gap is several times that of aluminum, so fewer quasiparticles are thermally excited at the same temperature~\cite{Kittel,TinkhamBook}. The characteristic voltage $I_cR_n$ of a tunnel junction, which scales with the gap, is also higher~\cite{Ambegaokar1963}. Josephson tunneling has been demonstrated in epitaxial Au/V heterostructures~\cite{Wei2016}. In a junction electrode, however, V is a thin film, strained by its substrate and covered by a metal cap against oxidation, and each of these can change $T_c$.

In V, superconductivity is mediated by phonons, and the transition temperature $T_c$ depends on the lattice: it increases when bulk V is compressed~\cite{Ishizuka2000}. Spin fluctuations, whose strength depends on the electronic density of states and hence on the lattice, weaken the phonon-mediated pairing~\cite{Rietschel1979,Gibson1989}. In V-based multilayers, $T_c$ decreases as the V layers become thinner~\cite{Koorevaar1994,Aarts1997}. In a capped film, $T_c$ is also lowered by the proximity effect, as superconducting pair correlations extend into the normal-metal cap [Fig.~\ref{fig:concept}(a)]. The size of this reduction depends on the thicknesses and electronic properties of both layers and on how readily electrons cross their interface~\cite{deGennes1964,Biagi1985,Aarts1997,Fominov2001}. Disorder can lower $T_c$ further~\cite{Finkelstein1994}.

Epitaxial V on MgO(001) is a model system for the effect of strain on a metal~\cite{Droulias2017,Xin2014,Backlund2025}. The cubic V lattice grows rotated by $45^\circ$ about the surface normal, so that the in-plane spacing of the substrate is 1.6\% smaller than the lattice parameter of bulk V~\cite{Backlund2025}. A coherent film is therefore compressed in the plane and expanded along the growth direction [Fig.~\ref{fig:concept}(a)]. In a series of Pd-capped V films studied by x-ray diffraction, this out-of-plane expansion is generally larger in thinner films and exceeds the elastic prediction in several of them~\cite{Backlund2025} [Fig.~\ref{fig:concept}(b)]. Such a distortion of the lattice can change $T_c$.

A transition can be broad even at zero field if the local $T_c$ varies across the film. If the only effect of a perpendicular field is to lower every local $T_c$ by the same amount, the resistance curves measured at different fields coincide after a shift along the temperature axis [Fig.~\ref{fig:concept}(d)]. The field can also cause dissipation of its own. It enters the film as vortices, and when vortices move, the film has a finite resistance at temperatures where it is still superconducting. Under a measuring current, pinned vortices can hop between pinning sites by thermal activation, and free vortices move in flux flow~\cite{Palstra1988,Kes1989,BardeenStephen1965} [Fig.~\ref{fig:concept}(c)]. Thermally activated hops broaden the low-resistance tail, so the curves no longer coincide after the shift. Flux flow, in contrast, mainly broadens the approach to the normal-state resistance. In bulk V, vortex motion has been studied through flux-flow resistance and noise~\cite{Usui1969,VanGurp1968}, and the vortex lattice by neutron scattering~\cite{ToftPetersen2018}.

Here we measure the resistance in perpendicular fields of the two films of the series that are superconducting above 1.9\,K, with V thicknesses of 122 and 90\,\AA. The 122\,\AA{} film has the out-of-plane lattice parameter predicted for a coherent film with elastic response. The 90\,\AA{} film is the thickest film of the series whose lattice parameter exceeds this prediction [Fig.~\ref{fig:concept}(b)], and the only one of them that becomes superconducting in our temperature range. After the temperature shift, the low-resistance curves of the thicker film nearly coincide, whereas the field broadens the tail of the thinner film beyond the shift. The temperature and field dependence of this tail are consistent with thermally activated vortex motion. We then compare the resistance above $T_c$ with the contribution of superconducting fluctuations, and estimate how much of the reduction of $T_c$ can be attributed to the Pd cap and how much may come from the V layer itself.

\section{Samples and measurements}
\label{sec:exp}
The samples belong to the series described in Ref.~\cite{Backlund2025}. MgO(001) substrates were annealed at 1000\,$^\circ$C in ultrahigh vacuum. V was deposited by dc magnetron sputtering in 5\,mTorr Ar at a substrate temperature of 538\,$^\circ$C and a rate of 0.08\,\AA/s. The Pd cap was deposited after the sample had cooled to room temperature. Layer thicknesses were obtained from fits of x-ray reflectivity data with \textsc{GenX}~\cite{Bjorck2007}, and the out-of-plane lattice parameter $c$ from the position of the V(002) reflection. These quantities, together with the residual resistance ratio and $T_c$, are listed in Table~\ref{tab:struct} for the five films measured in transport. Only the 122 and 90\,\AA{} films become superconducting above 1.9\,K, the lowest temperature of our measurements.

\begin{table}[b]
\caption{Structure and transition temperature of the MgO/V/Pd films. Layer thicknesses are from x-ray reflectivity, and $c$ is the out-of-plane lattice parameter from the V(002) reflection. $\Delta c/a_\mathrm{V}$ is the expansion relative to bulk V, $a_\mathrm{V}=3.027$\,\AA{}~\cite{Backlund2025}. The transition temperature $T_c$ is the temperature-axis intercept of a linear fit to the fields at which the resistance is half its normal-state value, with the standard error of the fit in parentheses. $T_c$ changes by up to 0.02\,K when the fit window is changed or the Werthamer-Helfand-Hohenberg (WHH) form~\cite{WHH1966} is used instead~\cite{SM}. RRR is the ratio of the bilayer resistance at 300\,K to its residual resistance between 5.5 and 10\,K, measured with the contact row parallel to a substrate edge.}
\label{tab:struct}
\begin{ruledtabular}
\begin{tabular}{cccccc}
$\dV$ (\AA) & $d_\mathrm{Pd}$ (\AA) & $c$ (\AA) & $\Delta c/a_\mathrm{V}$ (\%) & RRR & $T_c$ (K)\\
\colrule
49(1) & 49(1) & 3.137 & 3.63 & 2.3 & $<1.9$\\
58(1) & 50(1) & 3.089 & 2.05 & 4.6 & $<1.9$\\
75(1) & 51(1) & 3.202 & 5.78 & 2.0 & $<1.9$\\
90(1) & 47(1) & 3.099 & 2.38 & 3.2 & 2.125(1)\\
122(1) & 48(1) & 3.080 & 1.75 & 5.8 & 3.189(3)\\
\end{tabular}
\end{ruledtabular}
\end{table}

The resistance was measured in a Quantum Design PPMS DynaCool with the Electrical Transport Option in four-probe ac mode at 1\,mA and 33.6\,Hz, with the magnetic field perpendicular to the film plane. The films were not patterned. A collinear row of four contacts was made by ultrasonic bonding of Al wires to the Pd cap. All data shown were taken with a row parallel to a substrate edge. A second row, along a substrate diagonal, is used to check the sheet resistance~\cite{SM}. %
Sheet resistances $\Rsq=FR$ are obtained with geometric factors $F$ calculated from the contact positions~\cite{SM}.%

At each temperature set point, we stabilized the temperature and recorded $R$ as we stepped the field up from zero. For the 90\,\AA{} film the grid covers 1.90--2.40\,K in steps of 20\,mK and $\mu_0H=0$--0.2\,T in steps of 5\,mT. For the 122\,\AA{} film it covers 1.9--4.0\,K in steps of 0.1\,K and 0--0.6\,T in steps of 10\,mT.

For each $R(H)$ curve, $H_x$ is the field at which $R=(x/100)R_n$, for $x=1$, 10, 50, 90, and 99. We determine the normal-state resistance $R_n$ separately for each curve, as the median of its three highest-field points. $H_1$ lies in the low-resistance tail and $H_{99}$ in the approach to $R_n$. We use $H_{50}$ as a resistive estimate of the perpendicular upper critical field $\Hcp$, because the midpoint is the least affected by the two ends of the transition.

\FloatBarrier
\section{Results and analysis}
\label{sec:results}
\subsection{Perpendicular upper critical field}
\label{sec:hc2}

\begin{figure*}[t]
\includegraphics[width=\textwidth]{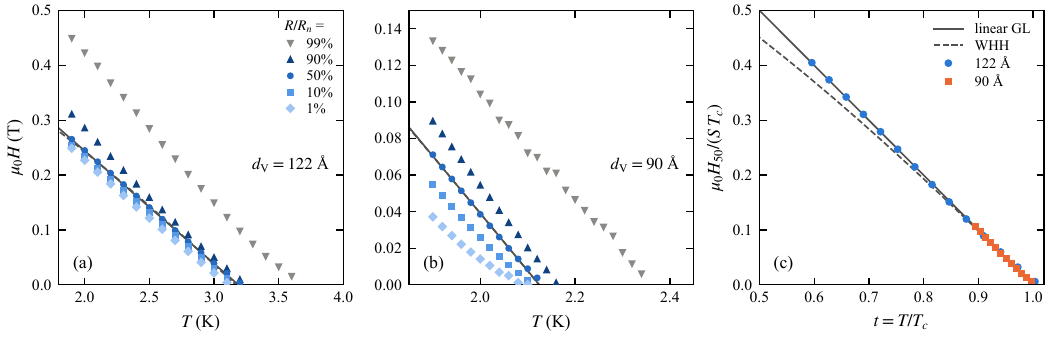}
\caption{(a), (b) Fields $H_x$ at which $R=(x/100)R_n$, for $x$ between 1 and 99, for the 122 and 90\,\AA{} films. Solid lines are fits of Eq.~(\ref{eq:GL}) and dashed lines fits of the Werthamer-Helfand-Hohenberg (WHH) theory~\cite{WHH1966} to the 50\% data. (c) Normalized midpoint field, $\mu_0H_{50}/(ST_c)$, versus $t=T/T_c$. The solid line is the GL form $1-t$, and the dashed line the WHH curve with the same initial slope.}
\label{fig:hc2}
\end{figure*}

The fields $H_x$ of both films are plotted in Figs.~\ref{fig:hc2}(a) and \ref{fig:hc2}(b). The fields rise almost linearly on cooling, over a much wider range below the zero-field transition for the 122\,\AA{} film. Near $T_c$, the Ginzburg-Landau (GL) form is~\cite{TinkhamBook}
\begin{align}
\mu_0\Hcp(T)&=\frac{\Phi_0}{2\pi\xi(T)^2}=\frac{\Phi_0}{2\pi\xi(0)^2}\left(1-\frac{T}{T_c}\right)\nonumber\\
&\equiv S\,(T_c-T),
\label{eq:GL}
\end{align}
where $\Phi_0=h/2e$ is the flux quantum and $\xi(T)=\xi(0)(1-T/T_c)^{-1/2}$ is the in-plane GL coherence length. We fit Eq.~(\ref{eq:GL}) to $H_{50}$ at temperatures where the zero-field resistance is below $0.01R_n$, so that the zero-field transition is complete and does not distort the midpoint. Here $T_c$ is the temperature-axis intercept, and $S$ is the magnitude of the slope (Table~\ref{tab:params}).

In Fig.~\ref{fig:hc2}(c), we scale the field by $ST_c$ and the temperature by $T_c$. The 122\,\AA{} data follow the linear GL form down to $t=T/T_c=0.6$. For a dirty superconductor with a single diffusion constant, in the theory of Werthamer, Helfand, and Hohenberg (WHH)~\cite{WHH1966} the initial slope is the same, but the curve bends downward and lies 7.5\% below the line at $t=0.6$~\cite{SM}. The 90\,\AA{} data cover only $t>0.9$, where the two forms coincide. Departures from the single-layer WHH form have been predicted for superconductor/normal-metal multilayers in which the two metals have different diffusion constants~\cite{Biagi1985}, as in a V/Pd bilayer. We therefore give the extrapolated midpoint field $\mu_0H_{50}(0)$ from both forms in Table~\ref{tab:params}, as a measure of its model dependence.

Both films have $\xi(0)\approx22$\,nm, the amplitude of the GL coherence length inferred from $H_{50}$, compared with V thicknesses of 12.2 and 9.0\,nm. If the coherence length normal to the film is comparable, as expected for cubic V, the vortices are straight across the thickness, and the fluctuations near $T_c$ are two-dimensional (2D) (Sec.~\ref{sec:tail}). Because the Pd cap conducts in parallel, $\rho=\Rsq\dV$, 3.8 and 9.0\,\textmu$\Omega$\,cm for the 122 and 90\,\AA{} films, is a lower bound for the resistivity of the V layer~\cite{Ravensburg2022,SM}. The residual resistance ratios of all bilayers are below 6 (Table~\ref{tab:struct}), compared with up to about 1500 in high-purity bulk V~\cite{Jung1977}, because of disorder or diffuse scattering at the film boundaries~\cite{Fuchs1938,Sondheimer1952}. The mean free path is therefore short, and we use the dirty-limit relation between the slope and an effective electron diffusion constant $D$ of the bilayer~\cite{WHH1966,Orlando1979},
\begin{equation}
D=\frac{4k_B}{\pi e S},
\label{eq:D}
\end{equation}
from which we obtain the values of $D$ in Table~\ref{tab:params}.

\begin{table}[b]
\caption{Parameters of the two superconducting films from linear fits $\mu_0H_{50}=S(T_c-T)$. Numbers in parentheses are standard errors of the fits, propagated with the covariance of $T_c$ and $S$. The range of $S$ from the 10\% and 90\% criteria is a measure of the dependence on the criterion. $\mu_0H_{50}(0)$, the resistive estimate of $\mu_0\Hcp(0)$, is extrapolated to $T=0$ with this straight line and with a fit of the WHH form to the same data. $\Rsq$ is the sheet resistance of the V/Pd bilayer, measured with the contact row parallel to a substrate edge and, as a check of the geometry, with a second row along a substrate diagonal~\cite{SM}.}
\label{tab:params}
\begin{ruledtabular}
\begin{tabular}{lcc}
 & 122\,\AA{} & 90\,\AA{}\\
\colrule
$S$ (T/K) & 0.206(1) & 0.313(3)\\
$S$, 10\% and 90\% criteria (T/K) & 0.20--0.24 & 0.26--0.35\\
$\xi(0)$ (nm) & 22.41(4) & 22.23(9)\\
$\mu_0H_{50}(0)$, linear (T) & 0.655(2) & 0.666(5)\\
$\mu_0H_{50}(0)$, WHH (T) & 0.489(4) & 0.470(4)\\
$D$ (cm$^2$/s) & 5.34(2) & 3.50(3)\\
$\Rsq$ ($\Omega$) & 3.10 & 9.98\\
$\Rsq$, diagonal row ($\Omega$) & 2.5 & 7.0\\
\end{tabular}
\end{ruledtabular}
\end{table}

\subsection{Field-temperature equivalence and \texorpdfstring{$T_c$}{Tc} inhomogeneity}
\label{sec:collapse}

\begin{figure*}[t]
\includegraphics[width=\textwidth]{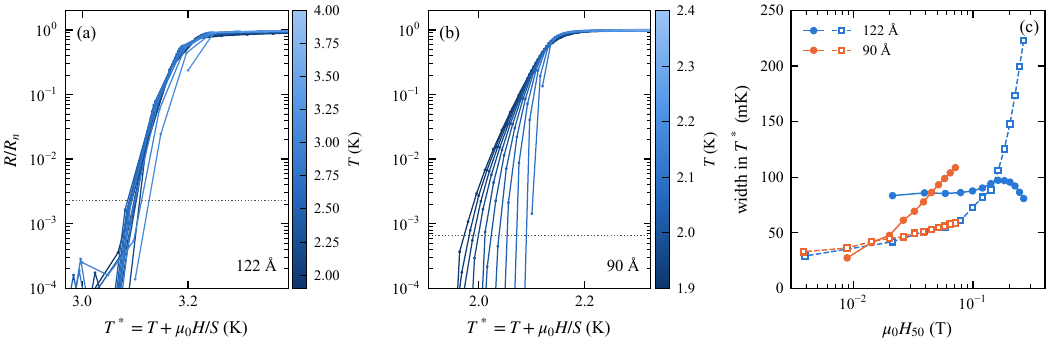}
\caption{(a), (b) Normalized resistance of all $R(H)$ curves versus the equivalent temperature $T^*=T+\mu_0H/S$ [Eq.~(\ref{eq:Tstar})], for the 122 and 90\,\AA{} films. Each field scan is colored by the temperature at which it was taken, and the points are the measured field steps. Dotted lines: 3\,m$\Omega$ resolution floor, as in Fig.~\ref{fig:taff}(a). (c) Width in $T^*$ of the lower half (1\% to 50\% of $R_n$, filled symbols) and the upper half (50\% to 90\%, open symbols) of each transition, versus the field $H_{50}$ at which $R=R_n/2$. If the field only shifted $T_c$, both widths would be independent of field.}
\label{fig:collapse}
\end{figure*}

We test the hypothesis that the field lowers the local $T_c$ at every position $\mathbf{r}$ by the same amount, $T_c(\mathbf{r},H)=T_c(\mathbf{r},0)-\mu_0H/S$, with the same slope $S$ throughout the film. The resistance at temperature $T$ and field $H$ then equals the zero-field resistance at the higher temperature $T+\mu_0H/S$, and all curves fall on one function [Fig.~\ref{fig:concept}(d)],
\begin{equation}
R(T,H)/R_n=\mathcal{F}(T^*),\qquad T^*=T+\mu_0H/S,
\label{eq:Tstar}
\end{equation}
where we call $T^*$ the equivalent temperature. Dissipation caused by the field itself, rather than by the lower $T_c$, makes the curves deviate from Eq.~(\ref{eq:Tstar}).

All $R(H)$ curves are plotted against $T^*$ in Figs.~\ref{fig:collapse}(a) and \ref{fig:collapse}(b), with $S$ from Table~\ref{tab:params}. To quantify deviations from Eq.~(\ref{eq:Tstar}), we determine the width in $T^*$ of the lower half (1\% to 50\% of $R_n$) and of the upper half (50\% to 90\%) of each transition [Fig.~\ref{fig:collapse}(c)]. If Eq.~(\ref{eq:Tstar}) holds, both are independent of field.

In the 122\,\AA{} film, the lower halves of all curves approximately coincide, from the 3\,m$\Omega$ resolution floor, $R/R_n\approx2\times10^{-3}$, to $R_n/2$ [Fig.~\ref{fig:collapse}(a)]. Up to 0.27\,T their width increases by about 20\,mK or less. Whether it increases at all depends on how $R(H)$ is interpolated between the 10\,mT field steps~\cite{SM}. The upper half of the transition widens from 29 to 223\,mK with increasing field, as expected for flux flow~\cite{BardeenStephen1965}.

In the 90\,\AA{} film [Fig.~\ref{fig:collapse}(b)], the upper half widens from 33 to 59\,mK. The lower half, in contrast, widens from 27 to 109\,mK as $\mu_0H_{50}$ increases from 0.01 to 0.07\,T. In Fig.~\ref{fig:hc2}(b), this appears as a lower slope of the 1\% line, 0.19\,T/K, compared with $S=0.313$\,T/K. The lower half of this transition cannot be described by a common shift of $T_c$.

The field affects the two films differently, although they have nearly the same $\mu_0H_{50}(0)$ and $\xi(0)$ (Table~\ref{tab:params}). Up to $\mu_0H_{50}=0.08$\,T, the upper halves of both films widen by about 30\,mK, but only the lower half of the 90\,\AA{} film widens [Fig.~\ref{fig:collapse}(c)]. In the 122\,\AA{} film, the near coincidence of the lower halves is consistent with a distribution of local $T_c$ in which all regions have nearly the same slope~\cite{Caprara2011,SM}. In the 90\,\AA{} film, two contributions can produce the extra broadening of the tail. Thermally activated vortex motion adds dissipation where the film is already superconducting. Spatial variations of the local slope can also broaden the tail if the slope varies together with the local $T_c$. No such correlation is found in the 122\,\AA{} film, but one cannot be excluded in the 90\,\AA{} film~\cite{SM}.

\subsection{Arrhenius analysis of the \texorpdfstring{90\,\AA{}}{90 A} film}
\label{sec:taff}

\begin{figure}[t]
\includegraphics[width=\columnwidth]{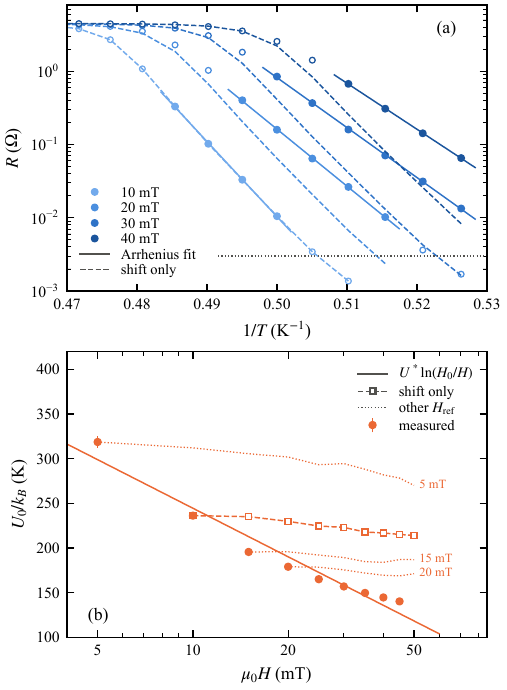}
\caption{(a) Arrhenius plot, $R$ versus $1/T$ at fixed field, for the 90\,\AA{} film. Solid lines are fits of Eq.~(\ref{eq:TAFF}) to the filled symbols, which lie in the range $10^{-3}<R/R_n<0.2$ and above $R=3$\,m$\Omega$ (dotted line). Open symbols are outside this range. Dashed lines are the shift-only resistance $R_\mathrm{shift}$ of Eq.~(\ref{eq:null}), calculated from the data at 10\,mT. (b) Apparent activation energies $U_0/k_B$ (filled circles, error bars are standard errors of the fits) with a fit of $U_0=U^*\ln(H_0/H)$ (solid line), where $U^*$ and $H_0$ are constants~\cite{SM}. Open squares are the apparent activation energies obtained by fitting the curves of Eq.~(\ref{eq:null}) with $\mu_0H_\mathrm{ref}=10$\,mT in the same way as the data. Dotted lines: the same for $\mu_0H_\mathrm{ref}=5$, 15, and 20\,mT, as labeled.}
\label{fig:taff}
\end{figure}

In the mixed state, moving vortices produce an electric field $E=Bv$, so the resistance is a measure of their average velocity $v$~\cite{TinkhamBook}. The current exerts a force on each vortex, which tilts the energy landscape, and pinned vortices leave their pinning wells by thermal activation over a barrier $U$~\cite{Anderson1962,AndersonKim1964} [inset of Fig.~\ref{fig:concept}(c)]. If the energy gained in a hop is small compared with $k_BT$, the resistance is Ohmic, and in this regime of thermally activated flux flow~\cite{Kes1989,Palstra1988,White1993}
\begin{equation}
R(T,H)=R_0\exp\!\left[-\frac{U_0(H)}{k_BT}\right].
\label{eq:TAFF}
\end{equation}

We take $R(T)$ at fixed field from the 90\,\AA{} data grid and fit $\ln R$ versus $1/T$ for $10^{-3}<R/R_n<0.2$ and $R>3$\,m$\Omega$, so that the flux-flow part of the transition is excluded. In Fig.~\ref{fig:taff}(a), $\ln R$ is approximately linear in $1/T$. The fitted points span 0.7 to 1.9 decades of resistance, with 3 to 6 temperatures per field. From the slope we obtain an apparent activation energy $U_0$~\cite{SM}, and $U_0/k_B$ decreases from 319\,K at 5\,mT to 140\,K at 45\,mT [Fig.~\ref{fig:taff}(b)]. $U_0$ changes by at most 3\% when the upper end of the window is moved from $0.05R_n$ to $0.5R_n$~\cite{SM}.

Some of this field dependence is expected even without vortex motion. Part of the tail is caused by $T_c$ inhomogeneity (Sec.~\ref{sec:collapse}), and curves related by a shift in temperature have different Arrhenius slopes, because $d\ln R/d(1/T)=-T^2\,d\ln R/dT$. To estimate this effect, we construct the resistance that the film would have if the field only shifted $T_c$, by translating the curve measured at a reference field $H_\mathrm{ref}$:
\begin{equation}
R_\mathrm{shift}(T,H)=R\!\left(T+\mu_0(H-H_\mathrm{ref})/S,\;H_\mathrm{ref}\right).
\label{eq:null}
\end{equation}
We fit $R_\mathrm{shift}$ on the measured temperature grid in the same way as the data. We use $\mu_0H_\mathrm{ref}=10$\,mT, because at lower fields the tail still contains the steep edge of the zero-field transition. Between 10 and 45\,mT, the apparent activation energy obtained from Eq.~(\ref{eq:null}) decreases by 9\%, while the measured $U_0$ decreases by 41\% [Fig.~\ref{fig:taff}(b)]. At 45\,mT the measured $U_0$ lies 17\%--50\% below the shift-only value for all four reference fields between 5 and 20\,mT [dotted lines in Fig.~\ref{fig:taff}(b)]. The field adds dissipation beyond the shift of $T_c$.

Because the vortex spacing, $a_0\approx(\Phi_0/B)^{1/2}=0.64$--0.20\,\textmu m between 5 and 50\,mT, is much smaller than the Pearl length of about 10\,\textmu m~\cite{Pearl1964}, the vortices are expected to form a 2D lattice [Fig.~\ref{fig:concept}(c)]. Its elastic constants and defect energies are set by $\varepsilon_0d$, the vortex line energy per unit length times the thickness~\cite{Blatter1994,SM}. In such a lattice, vortices can move by plastic creep, the thermally activated separation of dislocation pairs~\cite{FGL1990,Fisher1980}. For the 90\,\AA{} film, the estimated barrier, 70--200\,K, is of the same order as the measured $U_0/k_B=140$--320\,K~\cite{SM}.

\begin{figure}[t]
\includegraphics[width=\columnwidth]{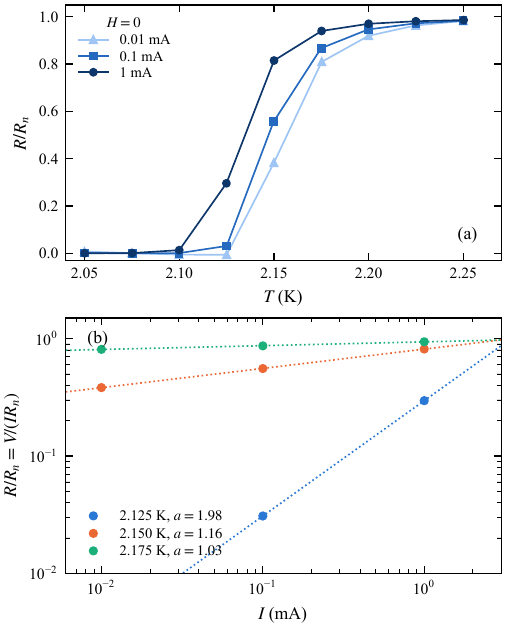}
\caption{Current dependence of the zero-field transition of the 90\,\AA{} film. (a) $R/R_n$ versus $T$ at 0.01, 0.1, and 1\,mA. Each curve is normalized to its own normal-state resistance. (b) $R/R_n=V/(IR_n)$ versus current at three temperatures. Dotted lines are power laws, $V\propto I^a$. Points below 3 times the noise level are omitted.}
\label{fig:current}
\end{figure}

The field scans were taken at 1\,mA. In zero field, the response of the 90\,\AA{} film at this current is nonlinear in the lower part of the transition, $V\propto I^a$ with $a$ up to 2, and linear above 2.2\,K (Fig.~\ref{fig:current})~\cite{SM}. Most likely, regions close to their own $T_c$ have a small critical current and are driven resistive by the measuring current. In a field, a hop over one vortex spacing at 1\,mA gains 8--23\,K, several times $k_BT$~\cite{SM}. The fitted $U_0$ are apparent activation energies at this drive, outside the low-current regime of Eq.~(\ref{eq:TAFF}). The shift-only curves of Eq.~(\ref{eq:null}) are built from data taken at the same current and fitted in the same way, so the comparison holds at 1\,mA.

Because of its lower sheet resistance and higher $T_c$, the 122\,\AA{} film has an estimated $\varepsilon_0d$ at least 4 times larger~\cite{SM}, which agrees with the weak field-induced broadening of its tail [Fig.~\ref{fig:collapse}(a)].

\subsection{Resistive tail above \texorpdfstring{$T_c$}{Tc}}
\label{sec:tail}

\begin{figure}[t]
\includegraphics[width=\columnwidth]{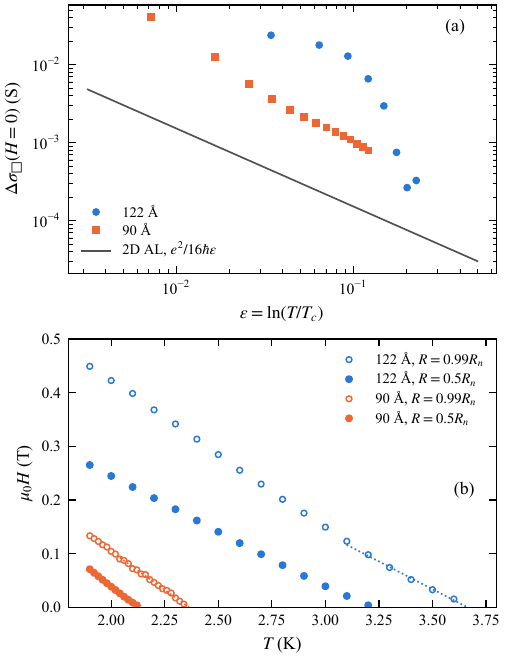}
\caption{(a) Excess sheet conductance above $T_c$ at zero field, $\Delta\sigma_\square=(R_n/R-1)/\Rsq$, versus $\epsilon=\ln(T/T_c)$. The solid line is the 2D Aslamazov-Larkin correction, Eq.~(\ref{eq:AL}). (b) $H_{99}$ (open symbols) and $H_{50}$ (filled symbols) for the 122 and 90\,\AA{} films. Dotted lines are linear fits to $H_{99}$ above $T_c$.}
\label{fig:tail}
\end{figure}

In both films, the zero-field resistance stays below $R_n$ over a wide temperature range above the fitted midpoint $T_c$ (see the 99\% points in Fig.~\ref{fig:hc2}). This rounding can come from regions with a local $T_c$ above the midpoint, or from superconducting fluctuations, which are present even in a homogeneous film. For a 2D film in the Gaussian regime, their contribution to the sheet conductance is the Aslamazov-Larkin (AL) term~\cite{AL1968,LarkinVarlamov}
\begin{equation}
\sigma_\mathrm{AL}=\frac{e^2}{16\hbar\epsilon},\qquad \epsilon=\ln(T/T_c).
\label{eq:AL}
\end{equation}
With the sheet resistances of Table~\ref{tab:params}, AL fluctuations lower the resistance by more than 1\% only within 15\,mK (122\,\AA) and 32\,mK (90\,\AA) of $T_c$. The Berezinskii-Kosterlitz-Thouless transition, which broadens the resistive transition of films with high sheet resistance~\cite{BMO1979,HalperinNelson1979}, lies within about 1\,mK of $T_c$~\cite{SM}. A rounding that extends several tenths of a kelvin above $T_c$ cannot be explained by either effect.

The measured excess sheet conductance $\Delta\sigma_\square=(R_n/R-1)/\Rsq$ is much larger than the AL term [Fig.~\ref{fig:tail}(a)]. Between 10\,mK above $T_c$ and $R\approx R_n$, its median ratio to $\sigma_\mathrm{AL}$ is about 40 for the 122\,\AA{} film and about 7 for the 90\,\AA{} film. Part of this excess can be a Maki-Thompson contribution, which adds to the AL term in films with weak pair breaking~\cite{Maki1968,Thompson1970,LarkinVarlamov} and is not included in Eq.~(\ref{eq:AL}). Extrapolating the 99\% line, we obtain an onset at 3.66\,K in the 122\,\AA{} film and 2.36\,K in the 90\,\AA{} film [Fig.~\ref{fig:tail}(b)]. For other criteria and normal-state backgrounds, the onset lies 0.35--0.72\,K (122\,\AA) and 0.08--0.28\,K (90\,\AA) above $T_c$~\cite{SM}, far beyond the range of the AL term.

We attribute the rounding to regions whose $T_c$ lies up to several tenths of a kelvin above the midpoint, further in the 122\,\AA{} film than in the 90\,\AA{} film. In 1000--3000\,\AA{} V films, steps in $R(H)$ have been attributed to a surface layer with different superconducting properties~\cite{Fogel1985}. Our attribution remains tentative, because the inferred onset depends on the normal-state background and the Maki-Thompson contribution is not quantified.

\section{Discussion: lattice expansion and the suppression of \texorpdfstring{$T_c$}{Tc}}
\label{sec:discussion}
The measured $T_c$ lies 41\% (122\,\AA) and 61\% (90\,\AA) below the bulk value of 5.4\,K~\cite{Radebaugh1966}. Neither fluctuations nor homogeneous disorder can account for this. Fluctuations shift $T_c$ by only about 1\,mK (Sec.~\ref{sec:tail}), and for $\Rsq\le10$\,$\Omega$ the enhanced Coulomb repulsion in a disordered film lowers $T_c$ by at most about 1\%~\cite{Finkelstein1994,SM}. The remaining possible causes are the proximity effect of the Pd cap and changes of the V layer itself.

In the Cooper limit, both layers are much thinner than the coherence lengths that govern the proximity effect, and the pairing interaction is averaged over the two layers~\cite{deGennes1964}. We write the resulting suppression of $T_c$ as
\begin{equation}
\ln\frac{T_{c0}}{T_c}=\eta\,\frac{N_\mathrm{Pd}d_\mathrm{Pd}}{N_\mathrm{V}\dV}\,\ln\frac{1.13\,\theta_D}{T_{c0}},
\label{eq:cooper}
\end{equation}
where $T_{c0}$ is the transition temperature of the V layer without the cap, $N$ is the density of states at the Fermi level, $\theta_D=380$\,K is the Debye temperature of V~\cite{Kittel}, and $\eta$ is a coupling factor, equal to 1 in the Cooper limit. With $\eta=1$ and bulk values, $T_{c0}=5.4$\,K and $N_\mathrm{Pd}/N_\mathrm{V}=0.96$ from the electronic specific heats~\cite{Kittel}, the $T_c$ calculated with Eq.~(\ref{eq:cooper}) is 1.0\,K for the 122\,\AA{} film and 0.6\,K for the 90\,\AA{} film, far below the measured values. The measured $T_c$ are reproduced with $\eta=0.32$ (122\,\AA) and 0.43 (90\,\AA). These values depend on the assumed $T_{c0}$ of uncapped V. A reduced coupling is expected for two reasons. The V layer is not much thinner than the coherence length of the proximity effect, $\xi_S=[\hbar D/(2\pi k_BT_c)]^{1/2}=(2/\pi)\,\xi(0)\approx14$\,nm: $\dV/\xi_S=0.86$ (122\,\AA) and 0.64 (90\,\AA). The pair amplitude therefore varies across the layer. A finite resistance of the V/Pd interface reduces the coupling further~\cite{Fominov2001}.

The two films cannot be described with a single coupling factor. With $\eta=0.32$, the $T_c$ calculated with Eq.~(\ref{eq:cooper}) is 2.7\,K for the 90\,\AA{} film instead of the measured 2.1\,K, and 2.2\,K for the 75\,\AA{} film [Fig.~\ref{fig:concept}(b)], which is not superconducting above 1.9\,K. The measured $T_c$ thus decreases faster with thickness than predicted for a constant coupling with the bulk $T_{c0}$. The size of this additional suppression depends on the model and is 0.3\,K for an inverse-thickness law~\cite{SM}. It can come from a coupling to the Pd that increases as the V layer becomes thinner, or from a lower $T_{c0}$ of the V layer itself.

A coupling that increases with decreasing $\dV$ is expected as $\dV/\xi_S$ decreases toward the Cooper limit. With the coupling factor of the 90\,\AA{} film, the $T_c$ calculated with Eq.~(\ref{eq:cooper}) is 1.6, 1.2, and 0.9\,K for the 75, 58, and 49\,\AA{} films, all below the lowest measured temperature of 1.9\,K.

Alternatively, the V layer itself can have a lower $T_{c0}$. For a film that is fully strained to the substrate and deforms elastically, we calculate from the elastic constants of V~\cite{Bolef1971} an out-of-plane lattice parameter $c=3.078$\,\AA{}~\cite{SM}. The 122\,\AA{} film has this value within 0.002\,\AA{} [Table~\ref{tab:struct} and Fig.~\ref{fig:concept}(b)], whereas the measured $c$ of the 90\,\AA{} film exceeds it by 0.021\,\AA, and that of the thinner films by up to 0.124\,\AA. The in-plane lattice parameter was not measured, but the Laue oscillations of the V(002) reflection, clear up to 122\,\AA{} and absent at 197\,\AA{} and above, are evidence of coherent growth below a critical thickness of 122--197\,\AA~\cite{Backlund2025}. Films of similar thickness in the same series differ in $c$ by up to 0.055\,\AA~\cite{Backlund2025}, so the difference between the two superconducting films may be due to sample-to-sample scatter rather than to a thickness trend. With $\eta=0.32$ for both films, the measured $T_c$ of the 90\,\AA{} film corresponds to $T_{c0}=4.4$\,K, 19\% below the bulk value. For coherent films, the unit-cell volumes of the two films differ by only 0.6\%. From the pressure dependence of $T_c$ in bulk V~\cite{Ishizuka2000}, we estimate a change of about 0.1\,K for this volume change~\cite{SM}, an order of magnitude less than required. The response to biaxial strain can differ from the hydrostatic one, and a lattice contribution is more likely to come from the tetragonal distortion or from a modified structure near the interface. Such an interface distortion beyond the elastic prediction lowers the magnetic moment and rotates the easy axis of thin epitaxial Fe layers on MgAl$_2$O$_4$(001)~\cite{Ravensburg2024}.

The residual resistance ratio decreases monotonically with the excess expansion, $c-3.078$\,\AA, across all five films (Table~\ref{tab:struct}). This includes the 58\,\AA{} film, which has a smaller excess expansion than the thicker 75 and 90\,\AA{} films and does not follow the thickness trend. The excess expansion is accompanied by stronger electron scattering. Hydrogen dissolved in V would produce both, because it expands the lattice and scatters electrons, but no hydrogen was found by nuclear reaction analysis in a 73\,\AA{} film of this series~\cite{Backlund2025}. %

The higher sheet resistance of the 90\,\AA{} film comes mostly from a higher resistivity of its V layer rather than from its smaller thickness, even when the parallel conduction of a comparable Pd cap is taken into account~\cite{SM}. The stronger scattering seen in the residual resistance ratio is thus located in the V layer. We find no sign of a stronger coupling to the Pd in the effective density of states of this film, inferred from $\Rsq$ and $S$~\cite{SM}, although such a coupling cannot be excluded, because the density of states is a property of the bilayer.

\section{Conclusions}
\label{sec:conclusions}
The two V/Pd bilayers have nearly the same extrapolated midpoint field $\mu_0H_{50}(0)$, and hence the same GL coherence length inferred from it, yet a perpendicular field affects them differently. In the 122\,\AA{} film, the field mainly shifts the transition to lower temperatures. After a common temperature shift, the low-resistance parts nearly coincide, and their width changes by about 20\,mK or less. In the 90\,\AA{} film, the field also broadens the low-resistance tail. This tail is approximately Arrhenius, with apparent activation energies of 140--320\,K at 1\,mA, consistent with thermally activated vortex motion. Because of the 3 times higher sheet resistance and the lower $T_c$ of this film, its estimated vortex-lattice energy is at least 4 times smaller. For thin V electrodes, the onset of dissipation cannot be inferred from the critical field alone.

If the uncapped V layer had the bulk $T_c$, the proximity effect of the Pd cap would account for the $T_c$ of the 122\,\AA{} film with about one third of the Cooper-limit coupling. The $T_c$ of the 90\,\AA{} film then lies 0.3--0.6\,K below the estimates for a thickness-independent coupling. In the same film, the out-of-plane lattice parameter exceeds the coherent elastic prediction and the V layer has a higher resistivity, whereas we find no sign of a stronger coupling to the Pd in the effective density of states. The extra suppression is described equally well by a stronger coupling and by a lower $T_c$ of the V layer, and separating the two requires data beyond transport. For junction electrodes, the $T_c$ of the 122\,\AA{} film remains more than twice that of aluminum, whereas the $T_c$ of thinner V layers decreases faster than predicted for the proximity effect of the cap alone. In future work, the two contributions could be separated with films of the same V thickness and different strains or cap layers, measured below 1.9\,K.

\begin{acknowledgments}
V.K. gratefully acknowledges financial support from the Faculty of Science and Technology at Uppsala University, for a sabbatical stay in 2025 in the group of Prof.~Peter Schiffer at Princeton University, during which the transport measurements were carried out, and sincerely thanks Prof.~Schiffer and his group for their hospitality. V.K. is also thankful to Dr.~Jorge Cayo and Prof.~Venkata Kamalakar Mutta, Uppsala University, as well as Prof.~Constantin Politis, University of Patras, Greece, for fruitful discussions. Dr.~Kristina Komander is acknowledged for support with the nuclear reaction analysis measurements. Dr.~Nanny Strandqvist and Bert Harrop at Princeton University are acknowledged for help with ultrasonic aluminum contacting of the films. The authors are thankful to Kopparberg MJH AB, Mora, Sweden, for financial support, and to the Swedish Research Council (VR-RFI, grant 2023-00155) for supporting the operation of the accelerator. G.K.P.\ acknowledges the important contribution of Task~51, Hydrogen Materials for Energy, of the International Energy Agency (IEA) Hydrogen Technology Collaboration Programme (TCP), and funding from the Swedish Energy Agency (Energimyndigheten), project P2026-02086.
\end{acknowledgments}

\section*{Data Availability}
The data and analysis code that support the findings of this article are available from the contact author upon reasonable request.

\section*{Conflicts of Interest}
The authors declare no conflicts of interest.

\section*{AI Use Disclosure}
We used Claude Opus 5.5 (Anthropic), through Claude Code, as a tool for the development of the analysis code and the data analysis, including the fits, interpolations, and figures, and for the revision of the text. The authors specified the analyses and the physical models, revised and approved the text, checked the fitted parameters and the figures against the measured data, checked the equations and references against the original sources, and take full responsibility for the content.

\fi%

\ifshowsm
\clearpage
\onecolumngrid
\begin{center}
{\large\bfseries Supplemental Material: Field-induced shift and broadening of the superconducting transition in epitaxial V/Pd bilayers}\\[1em]
Sven Backlund, Daniel Primetzhofer, Gunnar K. P\'alsson, and Vassilios Kapaklis\\[0.5em]
{\small\itshape Department of Physics and Astronomy, Uppsala University, Box 524, SE-751 20 Uppsala, Sweden}
\end{center}
\vspace{1em}
\twocolumngrid
\setcounter{section}{0}\setcounter{equation}{0}\setcounter{figure}{0}\setcounter{table}{0}
\renewcommand{\theequation}{S\arabic{equation}}
\renewcommand{\thesection}{S\arabic{section}}
\renewcommand{\thetable}{S\arabic{table}}
\renewcommand{\thefigure}{S\arabic{figure}}

\section{Contact geometry and sheet current}
\label{sm:geometry}
The films were not patterned. Each was measured on its $10\times10$\,mm$^2$ substrate with collinear rows of four Al wires ultrasonically bonded to the Pd cap, and we measured the contact positions on photographs of the substrates. For the rows used in the main text, which run parallel to a substrate edge, the adjacent contact spacings are 1.355, 1.444, and 1.239\,mm (122\,\AA) and 1.323, 1.897, and 0.889\,mm (90\,\AA), and the contacts lie 0.48--0.54\,mm (122\,\AA) and 1.09\,mm (90\,\AA) from the nearest edge. With current through contacts 1 and 4 and voltage across contacts 2 and 3, the sheet resistance is $\Rsq=FR$ with
\begin{equation}
F=\frac{2\pi}{L_0+L_1},\qquad L_0=\ln\frac{r_{13}r_{24}}{r_{12}r_{34}},
\label{eq:F}
\end{equation}
where $r_{ij}$ is the distance between contacts $i$ and $j$, $L_0$ is the term of an infinite sheet, and $L_1$ is the same term for image contacts mirrored at the nearest edge, across which no current flows. We obtain $F=2.385$ (122\,\AA) and 2.194 (90\,\AA), compared with 4.196 and 3.092 for an infinite sheet.

Each film also has a second row along a substrate diagonal, with spacings of 1.77--2.00\,mm (122\,\AA) and 1.87--1.97\,mm (90\,\AA) and $F=3.389$ and 3.493. In zero field the sheet resistances measured with this row are 18\% (122\,\AA) and 30\% (90\,\AA) lower than with the edge row, which we take as the systematic uncertainty of $\Rsq$. For the 90\,\AA{} film, the slope $S$ from field scans with the diagonal row is the same within 0.3\%, and $T_c$ is 20\,mK lower.

For the same point-contact model with the image at the nearest edge, the sheet current density between the voltage contacts of the 90\,\AA{} film is $K=0.23$--0.29\,A/m at 1\,mA, 0.24\,A/m on average.

\section{Parallel conduction of the \protect\NoCaseChange{Pd} cap}
\label{sm:shunt}
The Pd cap conducts in parallel with the V layer, $1/\Rsq=1/R_\mathrm{V}+1/R_\mathrm{Pd}$, where $R_\mathrm{V}=\rho_\mathrm{V}/\dV$ and $R_\mathrm{Pd}=\rho_\mathrm{Pd}/d_\mathrm{Pd}$ are the sheet resistances of the two layers~\citeS{Ravensburg2022}. A parallel layer can only lower the sheet resistance, so $R_\mathrm{Pd}$ is at least $\Rsq$ of the 49\,\AA{} film, 15.7\,$\Omega$ at 5.5--10\,K with its edge row ($F=3.245$). With $d_\mathrm{Pd}=49$\,\AA, we obtain $\rho_\mathrm{Pd}\ge7.7$\,\textmu$\Omega$\,cm, and 8.6\,\textmu$\Omega$\,cm with the diagonal row ($F=3.819$). We apply this bound to the caps of the 90 and 122\,\AA{} films, which have similar thicknesses and were deposited in the same way. All sheet resistances in this section are from the 0.1\,mA runs at 5.5--10\,K, which lie within 6\% of the values in Table~\ref{tab:params} of the main text.

Between no parallel conduction and this bound, $R_\mathrm{V}$ is 1--1.25 times $\Rsq$ for the 122\,\AA{} film and 1--2.8 times $\Rsq$ for the 90\,\AA{} film with the edge rows (1--1.16 and 1--1.6 with the diagonal rows). The correction is larger for the more resistive film, so the ratio of the V resistivities of the 90 and 122\,\AA{} films increases from 2.4 to 5.4 (2.1 to 2.9), and the ratio of $\varepsilon_0d\propto T_c/R_\mathrm{V}$ of the 122 and 90\,\AA{} films from 4.9 to 11 (4.3 to 6.0). For $\varepsilon_0d$, the two limits correspond to two assumptions about the proximitized Pd: with $\Rsq$ it carries supercurrent in proportion to its normal-state conductance, and with $R_\mathrm{V}$ it carries none. The two cannot be distinguished with the normal-state data. For equal V resistivities, $\rho_\mathrm{Pd}$ of the cap of the 122\,\AA{} film would have to be at most 2.7\,\textmu$\Omega$\,cm (2.3\,\textmu$\Omega$\,cm), well below the bound. If the caps are comparable, the higher sheet resistance of the 90\,\AA{} film therefore comes from its V layer. The values of RRR in Table~\ref{tab:struct} of the main text are those of the bilayers. If the resistivity of the cap follows Matthiessen's rule with the phonon contribution of bulk Pd, the V layers alone have a higher RRR, and that of the 122\,\AA{} film remains the higher one.

\section{Upper critical field}
\label{sm:hc2}
The Pauli limit, $\mu_0H_P\approx(1.84\,\mathrm{T/K})\,T_c=5.9$ and 3.9\,T for the two films~\citeS{Clogston1962,Chandrasekhar1962}, lies far above the measured fields, so that Pauli paramagnetism and spin-orbit scattering can be neglected. In the theory of Werthamer, Helfand, and Hohenberg (WHH) for a dirty superconductor~\citeS{WHH1966}, the upper critical field then obeys
\begin{equation}
\ln\frac{1}{t}=\psi\!\left(\frac12+\frac{\bar h}{2t}\right)-\psi\!\left(\frac12\right),\qquad \bar h=\frac{4}{\pi^2}\,\frac{\mu_0H_{c2}}{S\,T_c},
\label{eq:WHH}
\end{equation}
where $t=T/T_c$ and $\psi$ is the digamma function. Equation~(\ref{eq:WHH}) has the same initial slope $S$ as the linear Ginzburg-Landau form of the main text, but it bends downward at lower temperatures and saturates at $\mu_0H_{c2}(0)=0.693\,ST_c$.

We fit both forms to the 50\% fields, using only temperatures at which the zero-field resistance is below $0.01R_n$. Closer to $T_c$ the 50\% field is affected by the width of the zero-field transition, which is not described by either form. The statistical uncertainty of $S$ is below 1\%. Larger systematic uncertainties come from the choice of criterion (the 10\% and 90\% criteria, Table~\ref{tab:params} of the main text) and, for the 90\,\AA{} film, from the fit range: $S$ is up to 7\% lower when the fit window is moved closer to $T_c$. The data for the 122\,\AA{} film extend to $t=0.6$, where Eq.~(\ref{eq:WHH}) lies 7.5\% (about 20\,mT) below the straight line. For the 10\% and 50\% criteria, the root-mean-square deviation of the best WHH fit is 2.4 to 3.6 times larger than that of the linear fit.

The standard error of $T_c$ from the linear fit, which includes the covariance of $T_c$ and $S$ (correlation coefficient $-0.88$ and $-0.89$), is 3\,mK (122\,\AA) and 1\,mK (90\,\AA). When the one or two warmest temperatures of the fit range, or the colder half of it, are excluded, $T_c$ changes by $-10$ to $+9$\,mK (122\,\AA) and $-3$ to $+3$\,mK (90\,\AA). With the WHH form fitted to the same data, $T_c$ is 20\,mK (122\,\AA) and 1\,mK (90\,\AA) lower. The temperature-axis intercepts of the 10\% and 90\% lines differ from $T_c$ by $-39$ and $+7$\,mK (122\,\AA) and by $-23$ and $+34$\,mK (90\,\AA). These offsets are a measure of the width of the transition.

\section{Resolution of the common-shift test}
\label{sm:collapse}
For the 122\,\AA{} film, the field step of 10\,mT corresponds to about 50\,mK in $T^*$, comparable to the width of the lower half itself, so the width depends on how $R(H)$ is interpolated between the steps. With linear interpolation in $R$, the width stays between 81 and 97\,mK up to 0.27\,T, and an unweighted linear fit versus $\mu_0H_{50}$ has a slope of $18\pm20$\,mK/T, with the uncertainty from the scatter of the widths. With interpolation in $\ln R$, the widths are 65--83\,mK and the slope is $70\pm9$\,mK/T. The lower half therefore widens weakly, by about 20\,mK or less up to 0.27\,T, with a size that depends on the interpolation, and the 1\% line has the slope of the 50\% line within 1.5\%. For the 90\,\AA{} film the two interpolations agree within a few mK.

For the lower halves to coincide, the regions of different $T_c$ must have nearly the same slope. A region with slope $S+\delta S$ is displaced in $T^*$ by $\mu_0H\,\delta S/S^2$, so with a correlation $\delta S=g\,\delta T_c$ the width is multiplied by $1+g\mu_0H/S^2$. From the widths of the 122\,\AA{} film we obtain $g=0.009\pm0.010$\,T/K$^2$ with linear and $0.045\pm0.006$\,T/K$^2$ with logarithmic interpolation. With the difference between the two films, $g=-0.10$\,T/K$^2$, the lower half of the 122\,\AA{} film would narrow to about a third of its zero-field width at 0.27\,T, so the $T_c$ variations within this film are not accompanied by the change of $S$ found between the films.

The upper half of the 122\,\AA{} transition widens from 29 to 223\,mK, and its 90\% line has a slope of 0.236\,T/K. If the local slopes were distributed independently of the local $T_c$, every part of the transition would be broadened by the same distribution of displacements $\mu_0H\,\delta S/S^2$. A spread large enough to widen the upper half, about 16\% of $S$, would then widen the lower half as well, whereas the lower half is compatible with a spread of at most 4\%.

For the 90\,\AA{} film, the 1\% and 90\% lines have slopes of 0.19 and 0.35\,T/K, compared with $S=0.313$\,T/K. These are effective slopes of the resistance criteria, from which the local slopes cannot be read directly. A variation of the local slope that is correlated with the local $T_c$ could produce the widening of the lower half, and the first-order displacement used above is not accurate for a slope change of this size. Because the constraint on such a correlation from the 122\,\AA{} film applies only to that film, the correlation cannot be excluded for the 90\,\AA{} film.

\section{Activation-energy analysis}
\label{sm:taff}
To compare $U_0$ with the energy scale of the vortex lattice, we estimate the vortex spacing $a_0\approx(\Phi_0/B)^{1/2}$, 0.64--0.20\,\textmu m between 5 and 50\,mT. In a film much thinner than the penetration depth $\lambda$, the supercurrents around a vortex extend over the Pearl length $\Lambda=2\lambda^2/d$~\citeS{Pearl1964}, about 10\,\textmu m (90\,\AA) and 2\,\textmu m (122\,\AA) with the dirty-limit BCS value of $\lambda$~\citeS{TinkhamBook}. Because $a_0\ll\Lambda$, the vortices interact strongly and are expected to form a 2D lattice, which we do not probe directly by transport. Its elastic constants and defect energies are set by $\varepsilon_0d=\Phi_0^2/(2\pi\mu_0\Lambda)$, where $\varepsilon_0=\Phi_0^2/(4\pi\mu_0\lambda^2)$ is the vortex line energy per unit length~\citeS{Blatter1994}.

In a 2D lattice, the vortices can move by plastic creep: thermally activated pairs of dislocations separate along the force, and the rows of vortices between them advance by one lattice spacing~\citeS{FGL1990}. The barrier is the energy of a dislocation pair, of the order of $\varepsilon_0d/16\pi$~\citeS{Fisher1980,Blatter1994}. It decreases logarithmically with the vortex density and remains finite as $J\to0$, so the response at low current is Ohmic~\citeS{FGL1990}.

A current density $J$ exerts a force $f=J\Phi_0d=K\Phi_0$ on each vortex, where $K=Jd$ is the sheet current density. For the 90\,\AA{} film at 1\,mA, $K\approx0.24$\,A/m between the voltage contacts (Sec.~\ref{sm:geometry}), so a hop over one lattice spacing gains $fa_0/k_B\approx23$\,K at 5\,mT and 8\,K at 45\,mT, several times $k_BT$, and a hop over the coherence length $\xi(T)\approx90$\,nm near $T_c$ still gains about 3\,K. For single-vortex hops the measuring current is therefore not small, consistent with the nonlinear response in zero field.

For plastic creep in a 2D vortex lattice, the barrier depends on field as~\citeS{FGL1990}
\begin{equation}
U_0(H)=U^*\ln(H_0/H),
\label{eq:log}
\end{equation}
where the energy scale $U^*$ is proportional to $\varepsilon_0d$, and $H_0$, at which the barrier vanishes, is expected to be of the order of the upper critical field. Fitting Eq.~(\ref{eq:log}) to the measured $U_0$, we obtain $U^*/k_B=78$\,K and $\mu_0H_0=0.23$\,T, of the same order as $\mu_0H_{50}(0)=0.47$--0.67\,T. The data are described equally well by a power law, $U_0\propto H^{-\alpha}$ with $\alpha\approx0.37$. Each Arrhenius fit is based on 3--6 temperatures, and the fields cover less than one decade, so the logarithmic form is not established by these data alone.

Near $T_c$, a barrier proportional to $\varepsilon_0d\propto\lambda^{-2}$ has the form $U=U_0(1-t)$. With this form, a constant is added to $\ln R$ and the Arrhenius slope is unchanged, so $U_0$ is the barrier extrapolated linearly to $T=0$. The form is an approximation: the logarithm in Eq.~(\ref{eq:log}) and the pinning potential add their own temperature dependence, and any other power of $1-t$ changes the Arrhenius slope near $T_c$. The values of $U_0$ are therefore apparent activation energies.

For the 90\,\AA{} film, $\varepsilon_0d/k_B\approx3.8\times10^3$\,K at $T=0$, with a systematic uncertainty of up to 40\% from $\Rsq$. The quantity comparable with $U_0$ is its linear extrapolation from near $T_c$, $2.65\,\varepsilon_0d(0)/k_B\approx1.0\times10^4$\,K~\citeS{TinkhamBook}. The dislocation-pair energy $\varepsilon_0d/16\pi$ is then about 200\,K. With the sheet resistance of the V layer alone (Sec.~\ref{sm:shunt}), $\varepsilon_0d$ is up to 2.8 times smaller, and the estimate lies between about 70 and 200\,K.

The shift-only curves are built from the measured data at the reference field, interpolated linearly in $\ln R$ between the grid temperatures, and fitted with the same resistance window, 3\,m$\Omega$ floor, and $R_n$ as the data. With $\mu_0H_\mathrm{ref}=5$, 10, 15, and 20\,mT, the measured $U_0$ at 45\,mT is 50\%, 35\%, 25\%, and 17\% below the shift-only value. The discrepancy decreases with the reference field because each reference curve already contains the broadening observed at its field.

We chose $0.2R_n$ as the upper end of the fit window. When it is moved to 0.05, 0.1, 0.3, or $0.5R_n$, $U_0$ changes by at most 3\% at any field, including the fits with only 3 to 6 points. Between 10 and 35\,mT, the measured $U_0$ then decreases by 37\%--38\% and the shift-only value by 8\%, for every cutoff.

At 4\,K the current-voltage characteristics of the 90\,\AA{} film are linear to within 0.5\% up to 10\,mA, so the contacts are Ohmic. In the lower part of the zero-field transition the response is nonlinear, $V\propto I^a$, with $a\approx2.0$ at 2.125\,K, from the 0.1 and 1\,mA points only, and $a=1.16$ over 2 decades of current at 2.15\,K. The midpoint of the transition shifts down by 10--12\,mK per decade of current. Current-induced unbinding of vortex-antivortex pairs~\citeS{HalperinNelson1979} would give such a nonlinearity only within about 1\,mK of $T_c$ (Sec.~\ref{sm:tail}). The comparison with the shift-only model is made at the same drive, so it holds at 1\,mA. Whether the additional dissipation persists at low current depends on how the nonlinearity changes with field, which cannot be established from the zero-field data.

\section{Fluctuations and the onset above \texorpdfstring{$T_c$}{Tc}}
\label{sm:tail}
For $\Rsq=3$--10\,$\Omega$, the Aslamazov-Larkin conductance $\sigma_\mathrm{AL}=e^2/(16\hbar\epsilon)$ becomes comparable to the normal-state sheet conductance $1/\Rsq$ only for $\epsilon<e^2\Rsq/16\hbar\approx10^{-4}$, i.e., within 0.3\,mK of $T_c$, and it lowers the resistance by 1\% at 15\,mK (122\,\AA) and 32\,mK (90\,\AA) above $T_c$. Because the sheet resistance is low, the Berezinskii-Kosterlitz-Thouless transition lies within about 1\,mK of $T_c$~\citeS{BMO1979,HalperinNelson1979}.

The onset temperature obtained by extrapolating the $H_x$ lines above $T_c$ to zero field depends on the criterion and on the normal-state background. With criteria between 97\% and 99\%, and with $R_n$ either constant or fitted linearly in $H$ to the five highest-field points, it lies 0.35--0.72\,K (122\,\AA) and 0.08--0.28\,K (90\,\AA) above $T_c$. The slope of the 99\% line of the 122\,\AA{} film, $0.207\pm0.008$\,T/K, equals that of the 50\% line, $0.206\pm0.001$\,T/K, but it decreases to $0.165\pm0.007$\,T/K at 97\% and depends on the background, so the critical field of the higher-$T_c$ fraction cannot be determined from these data.

\section{Effective thickness from the density of states}
\label{sm:dos}
The slope $S$ is determined by the diffusion constant of the electrons that form the superconducting state, whereas the sheet conductance includes all conduction electrons. Combining the two through the Einstein relation, $1/\Rsq=e^2N_\square D$, we obtain the areal density of states $N_\square$ at the Fermi level. If only the V layer contributed, $N_\square$ would equal $N_\mathrm{V}\dV$, where $N_\mathrm{V}=3\gamma_\mathrm{V}/(\pi^2k_B^2)=1.77\times10^{48}$\,J$^{-1}$\,m$^{-3}$ is the density of states of bulk V, obtained from $\gamma_\mathrm{V}=9.26$\,mJ\,mol$^{-1}$\,K$^{-2}$~\citeS{Kittel}. We use the density of states derived from $\gamma$, which includes the electron-phonon enhancement, because the diffusion constant obtained from $S$ is renormalized in the same way. We express the result as an effective thickness, $d^*=N_\square/N_\mathrm{V}$. Because $S$ is taken at the 50\% criterion and in the dirty-limit relation the bilayer is treated as a single layer, $d^*$ is an effective quantity of the V/Pd bilayer, not the density of states of the V layer alone.

We find $d^*=13.3$\,nm for the 122\,\AA{} film and 6.3\,nm for the 90\,\AA{} film. Pd has almost the same density of states per volume as V ($\gamma_\mathrm{Pd}=9.42$\,mJ\,mol$^{-1}$\,K$^{-2}$~\citeS{Kittel}, $N_\mathrm{Pd}/N_\mathrm{V}=0.96$). If the Pd layer took full part in the superconducting state, as in the Cooper limit of the proximity effect~\citeS{deGennes1964,Fominov2001}, we would expect $d^*\approx\dV+d_\mathrm{Pd}=17.0$ and 13.7\,nm. The measured values, $1.09\,\dV$ and $0.70\,\dV$, are close to $\dV$. This comparison depends on the geometric factors of the unpatterned films. With the diagonal contact rows (Sec.~\ref{sm:geometry}), the sheet resistances are 18\% (122\,\AA) and 30\% (90\,\AA) lower, and hence $d^*=16.2$\,nm ($1.33\,\dV$) and 9.0\,nm ($1.00\,\dV$). For the 90\,\AA{} film $d^*$ stays well below $\dV+d_\mathrm{Pd}$ with both contact rows, whereas for the 122\,\AA{} film a substantial contribution of the Pd cannot be excluded. Without the current carried by the Pd cap (Sec.~\ref{sm:shunt}), $d^*$ of the 90\,\AA{} film is lower still, down to 2.3\,nm (edge row) and 5.5\,nm (diagonal row).

\section{Lattice parameter and suppression of \texorpdfstring{$T_c$}{Tc}}
\label{sm:discussion}
For a film that is fully strained to the substrate and deforms elastically, the out-of-plane lattice parameter of the cubic crystal follows from the in-plane compression and the elastic constants $C_{11}$ and $C_{12}$~\citeS{Birch1995,Backlund2025},
\begin{equation}
c=a_\mathrm{V}-\frac{2C_{12}}{C_{11}}\left(\frac{a_\mathrm{MgO}}{\sqrt{2}}-a_\mathrm{V}\right),
\label{eq:elastic}
\end{equation}
with $a_\mathrm{MgO}/\sqrt{2}=2.978$\,\AA{} and $a_\mathrm{V}=3.027$\,\AA. With the room-temperature values $C_{11}=231.0$\,GPa and $C_{12}=120.2$\,GPa of V~\citeS{Bolef1971}, we obtain $c=3.078$\,\AA. If the films are fully coherent with the substrate, the unit-cell volume is 1.5\% smaller than in bulk V for the 122\,\AA{} film and 0.9\% smaller for the 90\,\AA{} film, and the tetragonal ratio $c\sqrt{2}/a_\mathrm{MgO}$ is 1.034 and 1.041, respectively. The in-plane lattice parameter was not measured~\citeS{Backlund2025}.

In a homogeneously disordered film, the enhanced Coulomb repulsion lowers $T_c$ by $\delta T_c/T_c\approx(r/6)\ln^3[\hbar/(k_BT_c\tau)]$, where $r=e^2\Rsq/(2\pi^2\hbar)$ and $\tau$ is the elastic scattering time~\citeS{Finkelstein1994}. For $\Rsq\le10$\,$\Omega$, $r\le1.2\times10^{-4}$, and the reduction is at most about 1\% for any realistic $\tau$.

The size of the additional suppression of the 90\,\AA{} film depends on the form of the model. The inverse-thickness law $T_c=T_{c0}(1-d_0/\dV)$ agrees with the Cooper-limit expression to first order in the suppression and has also been used for the reduced ordering temperatures of thin magnetic layers and of hydrogen in thin V layers~\citeS{Xin2014}. With the bulk $T_{c0}$, we obtain $d_0=50$\,\AA{} (122\,\AA) and 55\,\AA{} (90\,\AA). With the value of the 122\,\AA{} film, we obtain $T_c=2.4$\,K for the 90\,\AA{} film, 0.3\,K above the measured value, compared with 0.58\,K for the Cooper-limit form. At $T_c/T_{c0}=0.59$ and 0.39 neither form is a controlled expansion, and we use the difference between them only as a measure of the model dependence.

Under hydrostatic pressure, $T_c$ of V increases from 5.3\,K to 17.2\,K at 120\,GPa~\citeS{Ishizuka2000}, on average by 0.1\,K/GPa. With the bulk modulus of V, 157\,GPa~\citeS{Bolef1971}, the difference of 0.6\% between the unit-cell volumes of the two coherent films corresponds to 1\,GPa and to a change of $T_c$ of about 0.1\,K.

\begingroup
\renewcommand{\bibnumfmt}[1]{[S#1]}%
\ifshowmain\renewcommand{\label}[1]{}\fi%

\endgroup
\fi%

\end{document}